\documentclass[aps,prl,reprint,superscriptaddress,notitlepage,nofootinbib,nobibnotes]{revtex4-2}
\usepackage[T1]{fontenc}
\usepackage[utf8]{inputenc}
\usepackage{lmodern}
\usepackage{amsmath,amssymb}
\usepackage{graphicx}
\usepackage{booktabs}
\usepackage{microtype}
\usepackage[colorlinks=true,citecolor=blue,linkcolor=blue,urlcolor=red]{hyperref}
\usepackage{placeins}
\hypersetup{pdfauthor={Yiyang Lu, Qingzhuo Xuan, Xinghong Li, Zhen Chen, Wenxin Zhang, Sanli Huang, Shangyuan Li, Xiaoping Zheng, Junqiu Liu, Xiaoxiao Xue},pdfsubject={Converted from the final Word manuscript}}

\newcommand{\balanceddisplays}{%
  \setlength{\abovedisplayskip}{9pt plus 2pt minus 2pt}%
  \setlength{\belowdisplayskip}{9pt plus 2pt minus 2pt}%
  \setlength{\abovedisplayshortskip}{9pt plus 2pt minus 2pt}%
  \setlength{\belowdisplayshortskip}{9pt plus 2pt minus 2pt}%
}

\makeatletter
\renewcommand{\frontmatter@thefootnote}{%
  \ifcase\csname c@\@mpfn\endcsname
  \or\@fnsymbol{2}%
  \or\@fnsymbol{1}%
  \else\@fnsymbol{\csname c@\@mpfn\endcsname}%
  \fi
}
\makeatother
\hypersetup{pdftitle={Superradiant and subradiant coupling for efficient microresonator nonlinear optics},pdfsubject={Final v9: compiled directly from main_paper_final_v2.docx}}
\begin{document}
\title{Superradiant and subradiant coupling for efficient microresonator nonlinear optics}
% Author order and affiliations parsed from main_paper_final_v2.docx.
\author{Yiyang Lu}
\thanks{These authors contributed equally to this work.}
\affiliation{Department of Electronic Engineering, Tsinghua University, Beijing 100084, China}
\author{Qingzhuo Xuan}
\thanks{These authors contributed equally to this work.}
\affiliation{Department of Electronic Engineering, Tsinghua University, Beijing 100084, China}
\author{Xinghong Li}
\thanks{These authors contributed equally to this work.}
\affiliation{Department of Electronic Engineering, Tsinghua University, Beijing 100084, China}
\author{Zhen Chen}
\thanks{These authors contributed equally to this work.}
\affiliation{International Quantum Academy, Shenzhen 518048, China}
\affiliation{Hefei National Laboratory, University of Science and Technology of China, Hefei 230088, China}
\author{Wenxin Zhang}
\affiliation{Department of Electronic Engineering, Tsinghua University, Beijing 100084, China}
\author{Sanli Huang}
\affiliation{International Quantum Academy, Shenzhen 518048, China}
\affiliation{Hefei National Laboratory, University of Science and Technology of China, Hefei 230088, China}
\author{Shangyuan Li}
\affiliation{Department of Electronic Engineering, Tsinghua University, Beijing 100084, China}
\author{Xiaoping Zheng}
\affiliation{Department of Electronic Engineering, Tsinghua University, Beijing 100084, China}
\author{Junqiu Liu}
\affiliation{International Quantum Academy, Shenzhen 518048, China}
\affiliation{Hefei National Laboratory, University of Science and Technology of China, Hefei 230088, China}
\author{Xiaoxiao Xue}
\email{xuexx@tsinghua.edu.cn}
\affiliation{Department of Electronic Engineering, Tsinghua University, Beijing 100084, China}

\begin{abstract}
Optical microresonators strongly enhance light--matter interactions and underpin diverse nonlinear photonic applications, yet maintaining optimal pump loading as nonlinear dynamics evolve remains challenging. Here, we harness superradiance and subradiance in coupled microresonators to programmably tailor both the resonance frequency and effective coupling rate of the pump mode. On a silicon nitride platform, this approach enables optical parametric oscillation, chaotic microcomb generation, and dissipative Kerr soliton formation, all with nearly complete pump depletion and high conversion efficiencies. Dynamic coupling optimization yields ultrabroadband soliton microcombs with output powers exceeding 300 mW and conversion efficiencies above 70\%. These findings establish superradiance and subradiance as a general mechanism for reconfigurable, high-efficiency nonlinear photonics in microresonators.
\end{abstract}
\maketitle
\balanceddisplays
In 1954, Dicke showed that emitters radiating into a common electromagnetic field can decay collectively \cite{ref1}, with constructive interference enhancing radiative decay (superradiance) and destructive interference suppressing it (subradiance). These effects have been observed in systems ranging from waveguide-coupled quantum dots \cite{ref2} to organic molecules \cite{ref3} and have been used to realize superradiant lasers \cite{ref4}, broadband photon storage \cite{ref5}, and subradiant optical mirrors \cite{ref6}. In integrated optics, a classical analog arises when multiple microresonators couple to a shared waveguide, where the relative phase of the emitted fields governs whether collective radiative decay is enhanced or suppressed \cite{ref7,ref8}.

By confining light to small volumes, microresonators enhance light--matter interactions for applications ranging from nonlinear frequency conversion \cite{ref9} and comb generation \cite{ref10} to quantum photonics \cite{ref11}. Efficient power conversion, however, also depends on coupling to the waveguide, which delivers the pump and extracts the generated light. The pump coupling that favors the onset of nonlinear interactions is not necessarily optimal once conversion draws substantial power from the pump. This trade-off is particularly acute for dissipative Kerr solitons (DKSs) \cite{ref10}, where the conditions required to initiate a soliton can differ from those needed to sustain a broadband comb at high efficiency. Strategies such as shifts of pump resonance, resonant coupling, and interferometric feedback have improved soliton conversion efficiency or extended comb bandwidth \cite{ref12,ref13,ref14,ref15}, yet simultaneously achieving a low initiation threshold, high converted power, and broad bandwidth remains challenging. Here, we harness superradiance and subradiance to adapt the effective pump coupling to the evolving nonlinear state. Combined with pump-resonance control, this approach markedly lowers the nonlinear threshold and enables high conversion efficiencies across distinct regimes, from optical parametric oscillation (OPO) to chaotic and soliton microcombs.

\section*{Results}

\begin{figure*}[!t]
\centering
\includegraphics[width=\textwidth]{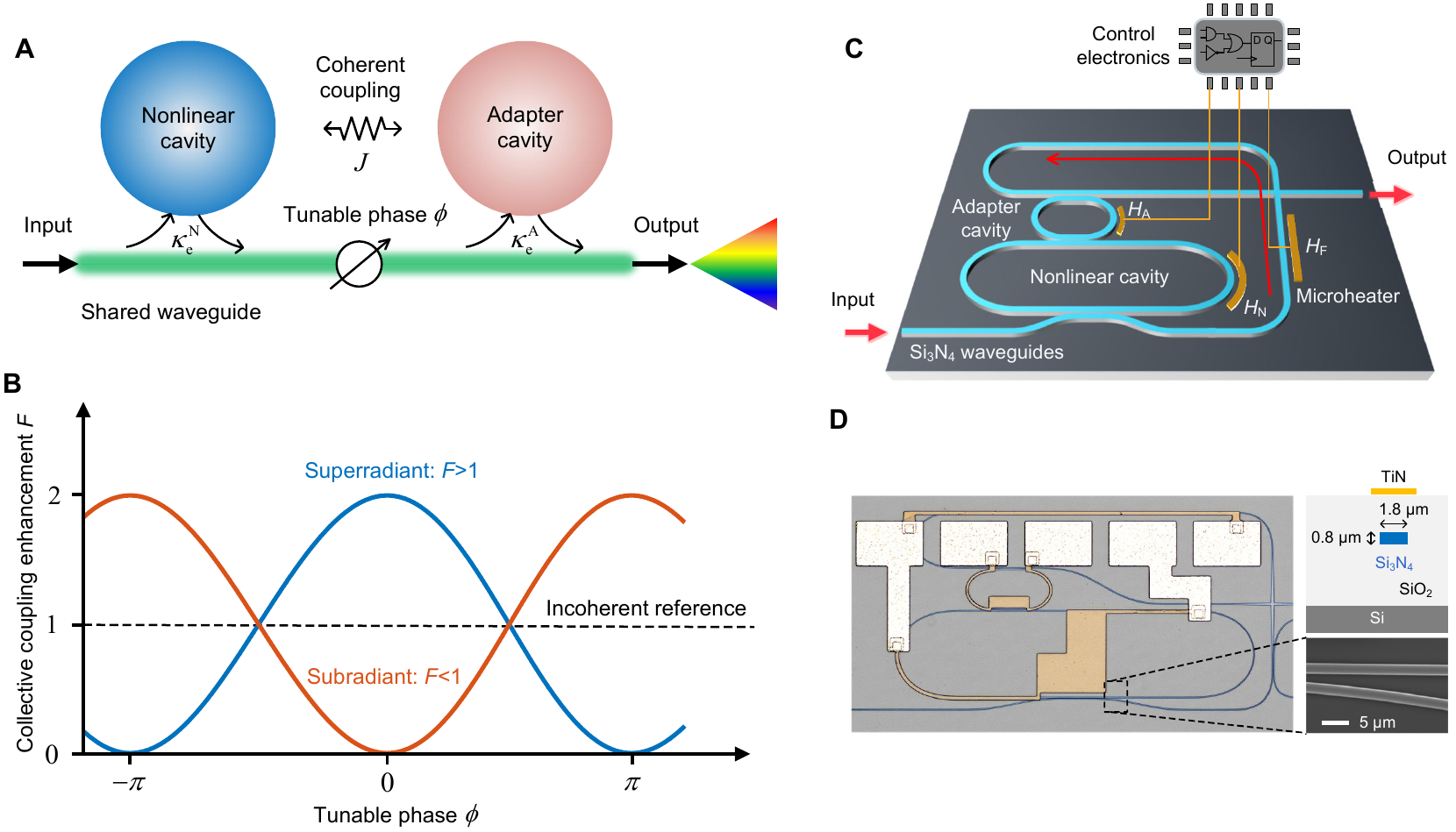}
\caption{\textbf{Control of superradiant and subradiant coupling in optical microresonators.} (A) The nonlinear cavity (NC) and adapter cavity (AC) exchange light via direct coherent coupling at a rate $J$ while radiating into a shared waveguide with a tunable propagation phase \(\phi\) between the coupling points. (B) Collective coupling enhancement of the supermodes relative to the incoherent reference for degenerate bare cavity resonances and equal bare external coupling rates (\(\kappa_{\mathrm{e}}^{\mathrm{N}} = \kappa_{\mathrm{e}}^{\mathrm{A}}\)). (C) Implementation of the scheme on a Si\textsubscript{3}N\textsubscript{4} chip. (D) Fabricated Si\textsubscript{3}N\textsubscript{4} device and waveguide cross section.}
\label{fig:fig1}
\end{figure*}

In our scheme, a nonlinear cavity (NC) and an adapter cavity (AC) exchange light via direct coherent coupling at a rate \(J\) while radiating into a shared waveguide with a tunable propagation phase \(\phi\) between the coupling points (Fig.~\ref{fig:fig1}A). Near degeneracy, the bare cavity modes hybridize into two supermodes (SMs). When \(J\) is large compared with both the bare resonance mismatch and the decay rates, and intrinsic losses are negligible, the complex SM detunings relative to the pump frequency \(\omega_{\mathrm{p}}\) are approximately
\begin{equation}
\begin{aligned}
{\widetilde{\delta}}_{\pm} \simeq {}& \overline{\delta} \pm \left( J + \sqrt{\kappa_{\mathrm{e}}^{\mathrm{N}}\kappa_{\mathrm{e}}^{\mathrm{A}}}\sin\phi \right)\\ &{}-i\left( {\overline{\kappa}}_{\mathrm{e}} \pm \sqrt{\kappa_{\mathrm{e}}^{\mathrm{N}}\kappa_{\mathrm{e}}^{\mathrm{A}}}\cos\phi \right).
\end{aligned}
\label{eq:supermode}
\end{equation}
Here, \(\delta_{j} = \omega_{j} - \omega_{\mathrm{p}}\) (\(j = N,A\) for the NC and AC) is the bare resonance detuning from the pump, \(\omega_{j}\) is the bare resonance frequency, and \(\kappa_{\mathrm{e}}^{j}\) is the external field decay rate; the overbars denote averages over the two cavities, \(\bar{\delta} = \left( \delta_{\mathrm{N}} + \delta_{\mathrm{A}} \right)/2\) and \({\bar{\kappa}}_{\mathrm{e}} = \left( \kappa_{\mathrm{e}}^{\mathrm{N}} + \kappa_{\mathrm{e}}^{\mathrm{A}} \right)/2\). The external decay rate of each SM is \(\kappa_{\mathrm{e}, \pm} = - \operatorname{Im}{\widetilde{\delta}}_{\pm}\). The interference term proportional to \(\cos\phi\) enhances radiative decay for one SM and suppresses it for the other, yielding a classical analog of superradiance and subradiance. At exact degeneracy with equal bare external coupling rates (\(\kappa_{\mathrm{e}}^{\mathrm{N}} = \kappa_{\mathrm{e}}^{\mathrm{A}}\)), the superradiant mode at \(\phi = 0\) radiates at twice the single-cavity rate, whereas the subradiant mode is decoupled from the waveguide and becomes a dark mode. Shifting \(\phi\) from 0 to \(\pi\) exchanges their roles (Fig.~\ref{fig:fig1}B). The full model, including SM compositions and intrinsic losses, is given in section 1 of the supplementary materials.

Nonlinear processes occur in the NC, while the AC remains linear. When the AC field adiabatically follows variations in both the NC pump field and the input drive, the AC can be eliminated to yield a single equation for the NC pump field (supplementary materials, section 2). In this reduced description, the AC modifies both the effective pump coupling rate and the pump detuning. When the driven field closely follows the selected SM, the effective pump coupling rate, defined with respect to the NC field, is \(\kappa_{\mathrm{ep}} \simeq - \operatorname{Im}{\widetilde{\delta}}_{\pm}/p_{\mathrm{N}}\), where \(p_{\mathrm{N}}\) is the fraction of SM energy in the NC. If the AC-induced correction varies little over the relevant complex-frequency shift, the additional pump detuning is approximately \(\delta_{\mathrm{a}} \simeq \operatorname{Re}{\widetilde{\delta}}_{\pm} - \delta_{\mathrm{N}}\). Together, the AC detuning \(\delta_{\mathrm{A}}\) and relative phase \(\phi\) enable programmable control over pump coupling and detuning, allowing the pump loading to be tailored for each nonlinear state.

\begin{figure*}[!t]
\centering
\includegraphics[width=\textwidth,height=0.7243\textwidth,keepaspectratio]{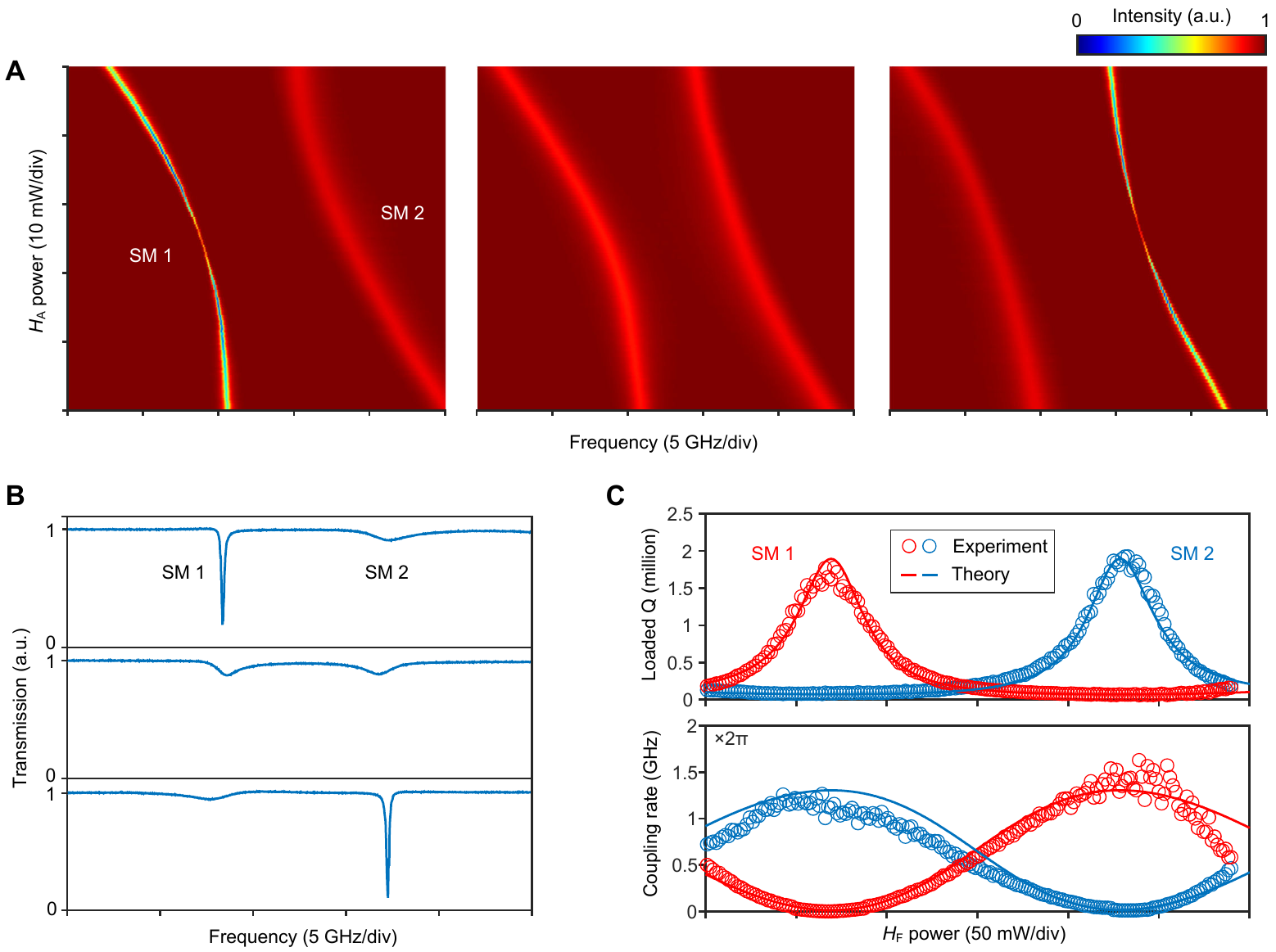}
\caption{\textbf{Linear characterization of the Si\textsubscript{3}N\textsubscript{4} chip.} (A) Transmission spectra showing an avoided crossing as the AC resonance is tuned across the NC resonance at three settings of the propagation phase. (B) Representative spectra showing opposite changes in the linewidth and visibility of the two supermodes (SMs). (C) Loaded quality factors (upper) and external coupling rates (lower) of the SMs as the \emph{H}\textsubscript{F} heater power is varied.}
\label{fig:fig2}
\end{figure*}

We implemented this scheme on an integrated silicon nitride (Si\textsubscript{3}N\textsubscript{4}) chip (Fig.~\ref{fig:fig1}, C and D) \cite{ref_PR_Ye}. The NC and AC have free spectral ranges (FSRs) of 100.1 and 387.2 GHz, respectively. Because their resonance spacings differ, the two cavities can be tuned into resonance at the pump while most other comb modes remain predominantly confined to the NC and largely retain the output coupling of the bare NC. Integrated microheaters \(H_{\mathrm{N}}\) and \(H_{\mathrm{A}}\) independently tune the NC and AC resonances, while \(H_{\mathrm{F}}\) controls the relative phase \(\phi\). Sweeping the AC resonance across the NC resonance produces an avoided crossing between the two SMs (Fig.~\ref{fig:fig2}A), with a measured splitting of approximately 9 GHz at degeneracy (\(\delta_{\mathrm{N}} \simeq \delta_{\mathrm{A}}\)). Varying \(\phi\) increases the extinction ratio of one resonance while decreasing that of the other (Fig.~\ref{fig:fig2}B), as predicted by Eq.~\eqref{eq:supermode}. The measured loaded quality factors (Q) vary with \(H_{\mathrm{F}}\) heater power in agreement with our model (Fig.~\ref{fig:fig2}C) and span a 28-fold range, from 0.071 to 2.0 million, corresponding to external coupling rates \(\kappa_{\mathrm{e}, \pm}/(2\pi)\) from 0.015 to 1.3 GHz. This wide tuning range demonstrates programmable control over the cavity--waveguide coupling condition.

\begin{figure*}[!t]
\centering
\includegraphics[width=\textwidth]{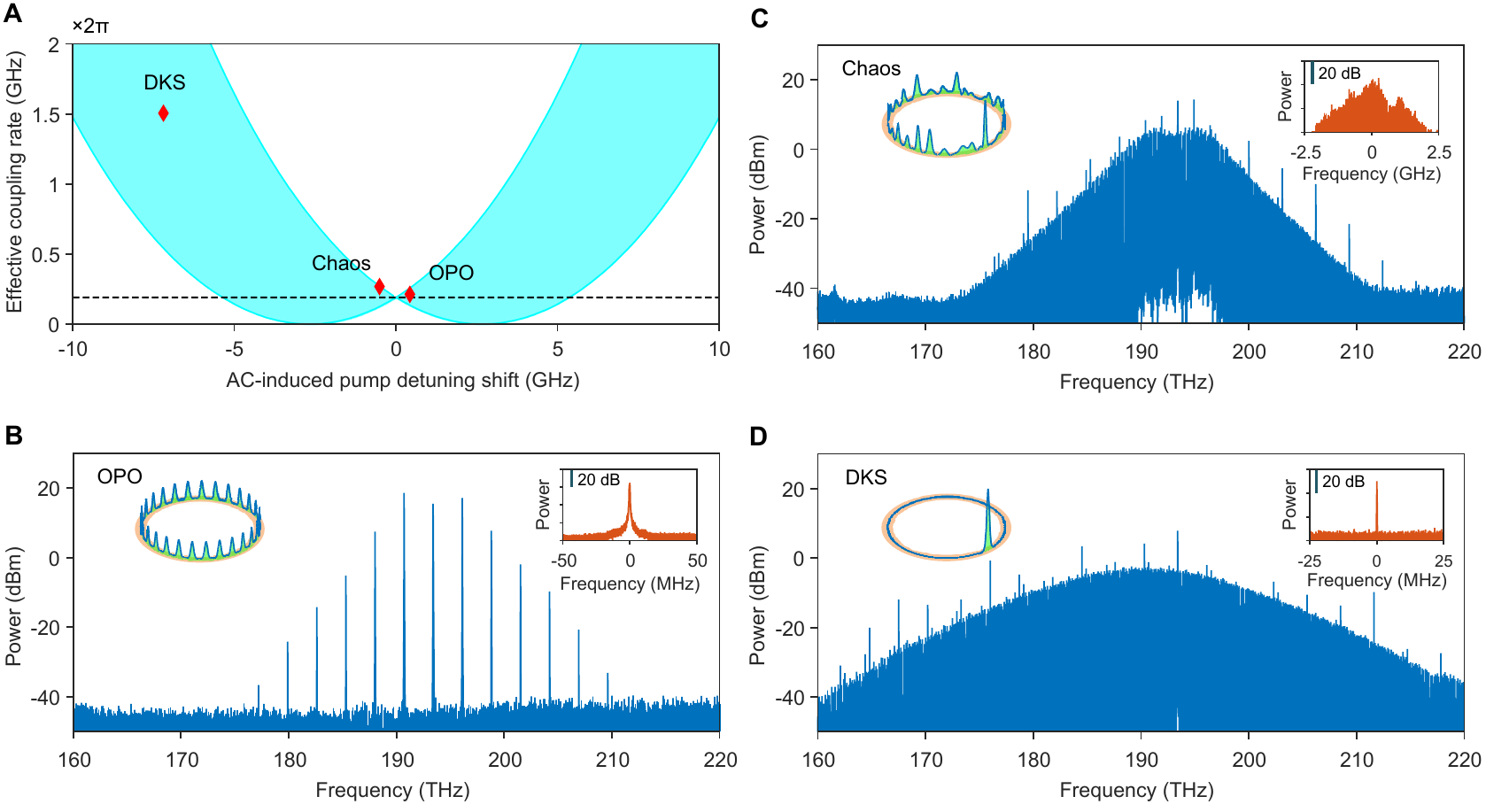}
\caption{\textbf{High-efficiency operation of a single Si\textsubscript{3}N\textsubscript{4} chip across distinct nonlinear regimes.} (A) AC-induced pump detuning shift and effective pump coupling rate for the different states. The cyan area indicates the region accessible by tuning the AC resonance and propagation phase. The black dashed line marks the bare NC coupling rate. (B) OPO state. (C) Chaotic state. (D) DKS state. The insets on the left illustrate the transient intracavity fields. The insets on the right show the radio-frequency beat notes. The measured power conversion efficiencies are 67.3\%, 85.0\%, and 63.3\%, with corresponding on-chip output powers of 139.6 mW, 308.6 mW, and 78.8 mW for the OPO, chaotic, and DKS states, respectively.}
\label{fig:fig3}
\end{figure*}

The Si\textsubscript{3}N\textsubscript{4} microresonators exhibit anomalous group-velocity dispersion and support several operating states enabled by the Kerr nonlinearity, including OPO, chaotic microcombs, and DKSs. Each state offers distinct spectral and coherence properties for applications ranging from low-noise microwave synthesis and parallel lidar ranging to high-capacity communications and dual-comb spectroscopy \cite{ref16,ref17,ref18,ref19,ref20,ref21,ref22}. Because these states arise from different nonlinear dynamics, their optimal pump coupling conditions generally differ. Figure~\ref{fig:fig3} illustrates programmable operation of a single device across all three regimes. By tuning the AC resonance and \(\phi\), we can use the same NC to generate OPO, chaotic microcomb, or DKS states. The OPO produces signal-idler pairs separated from the pump by 27 cavity FSRs (Fig.~\ref{fig:fig3}B), whereas both chaotic and DKS microcombs exhibit 1-FSR mode spacing (Figs.~\ref{fig:fig3}, C and D). Measured power conversion efficiencies reach 67.3\%, 85.0\%, and 63.3\% for the OPO, chaotic, and DKS states, corresponding to output powers of 139.6 mW, 308.6 mW, and 78.8 mW (excluding the residual pump), respectively. Radio-frequency beat-note measurements characterize field coherence (Fig.~\ref{fig:fig3}, B to D, insets), showing narrow, low-noise beat notes for the OPO and DKS states and a broadband, noise-like spectrum for the chaotic microcomb.

\begin{figure*}[!t]
\centering
\includegraphics[width=0.90\textwidth]{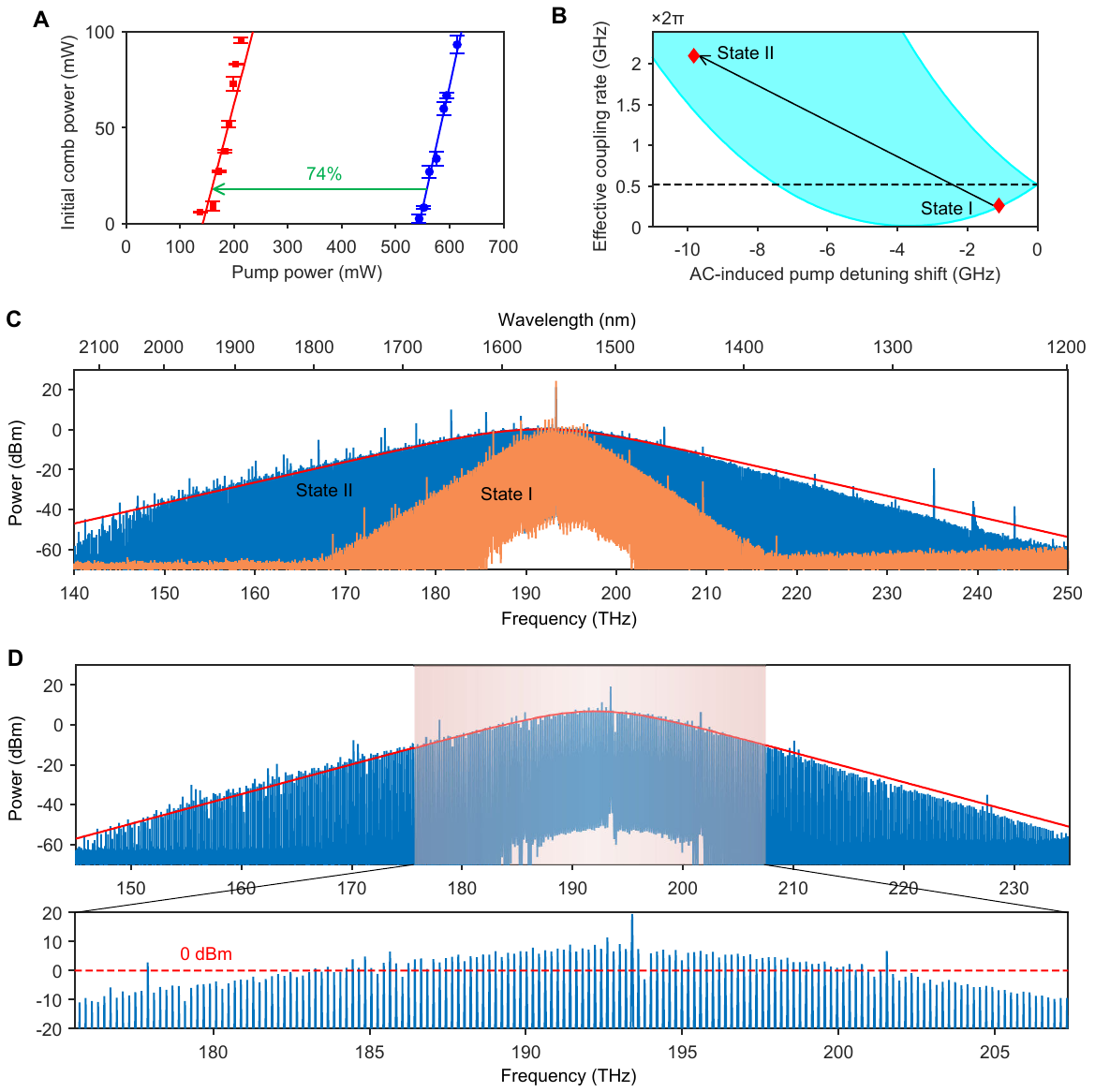}
\caption{\textbf{Dynamic optimization of ultrabroadband high-power DKS microcombs. (A)} Parametric threshold measurements. Programmable pump coupling control (red) reduces the parametric threshold by 74\% compared with a conventional single microresonator (blue). \textbf{(B)} AC-induced pump detuning shift and effective pump coupling rate during soliton initiation and optimization. The cyan area indicates the region accessible by tuning the AC resonance and propagation phase. The black dashed line marks the bare NC coupling rate. (C) Comb spectra after soliton initiation (state I, brown) and optimization (state II, blue). The red lines show fits of the spectral envelopes to a squared hyperbolic secant function. The ultrabroadband microcomb in state II has a spectral FWHM of 14.8 THz, an on-chip output power of 226.9 mW, and a conversion efficiency of 56.6\%. (D) Two-soliton crystal state with a FWHM of 10.3-THz, an on-chip output power of 323.2 mW, and a conversion efficiency of 74.6\%. The spectrum contains 85 lines above 1 mW, with an average of 3.5 mW across those 85 lines.}
\label{fig:fig4}
\end{figure*}

Depletion of the transmitted pump reaches 89.5\%, 93.1\%, and 97.6\% for the OPO, chaotic and DKS states, respectively, reflecting efficient pump loading across all three regimes. To excite each state, we scan the pump laser from shorter to longer wavelengths into the SM resonance and then tune the AC resonance and \(\phi\) to maximize conversion efficiency. We estimate the AC-induced pump detuning shift and effective pump coupling rate from the theoretical model using parameters extracted via backward-propagating hot-cavity transmission measurements \cite{ref23} (Fig.~\ref{fig:fig3}A; supplementary materials section 4). At optimum coupling, the pump detuning relative to the bare NC resonance is balanced by both the AC-induced detuning shift and the Kerr shift, yielding near-zero hot-cavity detuning. Simultaneously, the effective external pump coupling rate matches the sum of the intrinsic and nonlinear loss rates, where the latter accounts for pump power transferred to other comb modes. The pump mode is thus effectively critically coupled, yielding strong pump depletion.

Among these regimes, the DKS state imposes the most stringent pump-loading requirements because both nonlinear loss and pump detuning evolve substantially during soliton formation. Consequently, achieving broadband DKS microcombs with both high output power and high conversion efficiency remains challenging in conventional microresonators, where soliton excitation typically requires a pump power well above the parametric threshold. By tuning superradiant and subradiant coupling in a second device with higher coupling rates, we generate ultrabroadband DKS microcombs with high output power. Programming the pump loading reduces the parametric threshold by 74\% relative to that of a conventional microresonator with an FSR and coupling rate comparable to those of the bare NC (Fig.~\ref{fig:fig4}A; supplementary materials section 3). We reach single-soliton operation at a pump power of 400.9 mW, below the 543.3-mW parametric threshold of the conventional microresonator. This demonstrates that programmable coupling markedly lowers the required pump power while preserving soliton outcoupling. Immediately after initiation, the DKS microcomb exhibits a conversion efficiency of 18.1\% at an estimated soliton-cavity detuning of 1.2 GHz (Fig.~\ref{fig:fig4}C, state I). Tuning the NC toward shorter wavelengths increases the soliton detuning. At the same time, we tune the AC and \(\phi\) to maintain optimal pump coupling. The DKS spectrum broadens and the output power rises monotonically. After optimization, the comb reaches 226.9 mW of output power at an estimated detuning of 9.0 GHz, corresponding to a conversion efficiency of 56.6\% (Fig.~\ref{fig:fig4}C, state II). The spectral envelope has a full width at half maximum (FWHM) of \(\sim\)14.8 THz (corresponding to a 21.3-fs transform-limited pulse). The spectrum contains 75 comb lines above 1 mW and 322 above 0.1 mW. Figure~\ref{fig:fig4}B tracks the corresponding AC-induced pump detuning shift and the effective pump coupling rate. During soliton initiation, the effective pump coupling rate is set \(\sim\)50\% below the bare NC coupling rate (which governs soliton outcoupling) to reduce the parametric threshold; it is then progressively increased with soliton detuning and power, ultimately reaching approximately four times the soliton outcoupling rate. Numerical simulations reproduce this behavior (supplementary materials section 3.3).

\looseness=-1
The same architecture also supports a perfect two-soliton crystal (Fig.~\ref{fig:fig4}D). Operating at a 200.2-GHz line spacing, it generates 323.2 mW of comb power at 74.6\% conversion efficiency, with 85 comb lines exceeding 1 mW (averaging 3.5 mW across those lines). Its 10.3-THz spectral FWHM corresponds to a 30.6-fs transform-limited pulse. To our knowledge, this represents the highest output power reported for an integrated DKS microcomb (supplementary materials section 5).

\section*{Conclusions}

Programmable superradiant and subradiant coupling addresses a central challenge in cavity-enhanced nonlinear photonics: maintaining optimal pump loading as the nonlinear state evolves. By independently controlling the pump-mode resonance and effective coupling rate, a single device sustains efficient operation across distinct nonlinear regimes. Dynamic optimization enables high-performance states that are difficult to access with conventional designs. In our experiments, conversion efficiency is currently limited by intrinsic microresonator losses and could be further improved through lower-loss fabrication. Although demonstrated here for Kerr nonlinearities in Si\textsubscript{3}N\textsubscript{4} microresonators, this principle should extend to cavity-enhanced Brillouin and Raman lasers as well as harmonic generation \cite{ref24,ref25,ref26,ref27}. Programmable superradiant and subradiant coupling thus offers a route toward compact nonlinear photonic systems that are both efficient and reconfigurable.

\FloatBarrier
\section*{Acknowledgments}
We acknowledge fruitful discussions with \mbox{Qi-Fan} Yang.~\textbf{Funding:} This work was supported by the National Natural Science Foundation of China (grant no. 62127805) and the Tsinghua--Toyota Joint Research Fund. J.L. acknowledges support from Quantum Science and Technology–National Science and Technology Major Project (grant no. 2023ZD0301500) and Shenzhen Science and Technology Program (grant no. RCJC20231211090042078 and KQTD20251201091722036). \textbf{Author contributions:} X.X. conceived the idea. Q.X. and X.L. designed the chip layouts. Y.L., Q.X., X.L., and W.Z. performed the experiments and numerical simulations. Z.C., S.H., and J.L. fabricated the chips. X.X. and Y.L. wrote the manuscript. S.L., X.Z., J.L., and X.X. supervised the project. All authors discussed the results and contributed to the manuscript.

% Slightly tighter reference leading keeps the final entry on page 6.
% Retain the original reference font size and all bibliography text.
\let\arxivoriginalbibfont\bibfont
\renewcommand{\bibfont}{\arxivoriginalbibfont\setlength{\baselineskip}{10pt}}
\bibliographystyle{unsrt}
\bibliography{references/main}

\end{document}